# A Machine Learning Post-processor to Mitigate Displacement Errors in Ensemble Quantitative Precipitation Forecasts

Tyreek Frazier,[a1] Aniruddha Pathak,[b] William A. Gallus, Jr.,[a] Kristie J. Franz[a], Somak Dutta[b]

[a] *Department of the Earth, Atmosphere, and Climate, Iowa State University, Ames, Iowa*

[b] *Department of Statistics, Iowa State University, Ames, Iowa*

ABSTRACT

Ensembles comprised of convection-allowing models have been shown to improve forecasts of heavy rain with warm-season convection. Although these ensembles improve the skill of quantitative precipitation forecasts (QPF), spatial displacement errors of precipitation remain problematic, especially in critical scenarios such as flood prediction. The present research aims to reduce spatial displacement errors in QPF through machine learning tools that use precipitation object attributes and near-storm environment parameters to predict precipitation centroid locations. Using the Method for Object-based Diagnostic Evaluation (MODE), precipitation object errors in High-Resolution Ensemble Forecast (HREF) members were characterized for 382 mesoscale convective events occurring in the warm seasons from 2018-2023. The MODE data and near-storm environment parameters were used to create a machine learning (ML)-based post-processor to correct displacement errors within the HREF ensemble. The ML-based post-processor was run in a pseudo-operational mode in real-time as part of the 2024 Flash Flood and Intense Rainfall (FFaIR) experiment. Probability-matched mean and probability of exceedance forecasts were generated and evaluated subjectively and objectively. The average precipitation centroid displacement error for the post-processed QPF ensemble improved by 46 km relative to the average displacement error of the original ensemble. When compared to the best HREF member, the NSSL 12z, the ensemble average improved by 19 km. The post-processed QPFs showed improved reliability compared to the HREF at several intensity thresholds. The critical success index of the probability-matched mean forecasts created for FFaIR showed similar performance between those derived from the original HREF QPF and those derived from the post-processed QPF.

## 1. Introduction

Accurately forecasting warm-season rainfall resulting from mesoscale convective systems (MCSs) has been a long-standing challenge. Although convection-allowing models (CAMs) have led to significant improvements (Clark et al. 2009), warm-season rainfall remains one of the most poorly forecast phenomena (Mullen and Buizza 2001; Fritsch and Carbone 2004; James et al. 2022; James & Schumacher 2025). One explanation for poor warm-season forecasts is the convective nature of the events that occur during this time of the year, which tend to be driven by weak large-scale forcing. The resolution of observations used to feed CAMs is not fine enough to resolve well the small-scale features (e.g. storm-scale outflow boundaries and horizontal convective rolls) that can trigger these convective events, and the CAMs themselves are unable to accurately resolve, or fully resolve processes important for the initiation and evolution of convection (e.g., Duda and Gallus 2013).

These limitations of CAMs and the observations used as CAM inputs are one likely explanation for the significant errors in the predicted location of precipitation from MCSs. Gallus et al. (2025) found that displacement errors are likely a larger component of total error than intensity or areal coverage errors for 24-h High-Resolution Ensemble Forecast (HREF) quantitative precipitation forecasts (QPFs). Evaluating the predicted precipitation centroid, Kiel et al. (2022) found average displacement errors at initiation hour to be 105 km and 148.8 km for the High-Resolution Rapid Refresh Ensemble (HRRRE; Kalina et al. 2021) and HREF (Roberts et al. 2020), respectively. Similarly, when evaluating several CAMs for the prediction of nocturnal convective events, Stelten and Gallus (2017) found average displacement errors ranging from 77-105 km at the hour of convective initiation (initiation hour).

[1] Corresponding author: Tyreek Frazier, Email: tyreekfrazier5@gmail.com

Another study analyzing the Weather Research and Forecasting Model (WRF) with convection-allowing grid spacings found that the average initiation hour displacement error for MCSs was 105 km (Duda and Gallus 2013). Analyses of MCS precipitation region centroids indicate the average displacement error for 18-h QPF from the HREF was 72 km (Kiel et al. 2022), while the median displacement error for 24-h QPF was 100 km (Gallus et al. 2025).

With warm-season rainfall from MCSs accounting for 30%-70% of the rainfall in the central United States (Fritsch et al. 1986), accurately predicting the location of the heaviest precipitation is critical for providing early warnings, particularly for flash flooding. Multiple studies have shown that relatively small displacement errors in predicted precipitation can make a significant difference in forecasted streamflow and flooding (Carlberg et al. 2020; Vergara et al. 2023; Gambini et al. 2025). Previous research has explored using the climatology of QPF displacement errors as a basis for spatially shifting precipitation forecasts to try to reduce location errors (Kiel et al. 2022; Hugeback et al. 2023). Kiel et al. (2022) analyzed the distribution of centroids for initiation hour and 0-18 h QPFs from the HRRRE and HREF for 30 MCSs. For both initiation hour and 0-18 h QPFs, the displacement errors of the HRRRE centroids had a general westward bias, whereas the HREF initiation hour displacement errors showed no such bias and were distributed randomly across the cartographic quadrants analyzed. The 0-18 h HREF QPF displacement errors showed a slight westward bias. Additionally, the systems tended to stay displaced in the same quadrant where they were initially displaced, indicating that a systematic correction might be possible (Kiel et al., 2022). Kiel et al. (2022) explored three different approaches to correct these displacement errors, finding that, on average, errors could be reduced by assigning weights to initiation hour displacements in each of the intercardinal directions (NE, NW, SE, SW) to adjust the 18-h QPF centroids.

Using the directional bias information and magnitude QPF displacement errors described by Kiel et al. (2022), Hugeback et al. (2023) randomly sampled centroid adjustments for the HRRRE and tested the adjusted QPF for hydrologic prediction. The resulting probabilistic streamflow forecasts were found to have improved reliability and more accurate forecasts of peak discharge timing relative to ensembles without shifted members. These prior studies show the potential for using information about centroid displacement to reduce QPF errors, particularly for hydrologic applications, but were limited in that they only used information about historical displacement errors. Atmospheric conditions, such as near-storm environment parameters, and information contained within the ensemble itself may be useful for estimating and correcting displacement errors in individual QPF. Relationships between meteorological variables and precipitation displacement may be revealed with machine learning (ML) tools, which are capable of analyzing large quantities of data simultaneously.

Increasingly, ML-based techniques are being shown to improve many different meteorological forecasts (McGovern et. al. 2023). Some recent efforts to apply ML to forecasting models include the use of tree-based methods and Neural Networks to improve ensemble hail forecasts (Manzato 2013; Gagne et al. 2017). Additionally, Gagne et al. (2014) trained ML algorithms on the 2010 Center for Analysis and Prediction of Storms Storm Scale Ensemble Forecast system and were able to improve the calibration and skill of the ensemble's probabilistic heavy precipitation forecasts. Overall, much of research using ML to forecast MCSs focuses on probabilistic forecasts of MCS initiation (e.g. Ahijevych et al. 2016), prediction of hazards (flash flooding, hail, and severe winds) resulting from MCSs (e.g. Cui et al. 2026), and a study which used deep learning algorithms to simulate MCS precipitation (0-6 h accumulated precipitation), achieving Equitable Threat Scores (ETS) that were higher than those of the Modern-Era Retrospective analysis for Research and Applications, version 2 at thresholds below 20 mm (Zhang et al. 2024). To our knowledge, no previous studies have attempted to improve deterministic MCS precipitation forecasts by applying ML-based post-processing to CAM QPFs. By using ML to post-process CAMs, the computational cost that would arise from increasing the resolution of these real-time CAMs is avoided, as ML can efficiently draw new connections to improve forecasts (McGovern et al. 2023).

In this study, an ML-based QPF post-processor was developed to correct MCS displacement errors in the HREF ensemble. Several ML algorithms were tested and trained using near-storm environment variables, along with information on the centroids, displacements, geometry, and intensity of a set of MCSs. While Zhang et al. (2024) improved ETSs at thresholds below 20 mm, their method did not improve skill at the 30 and 50 mm thresholds. In contrast, we aimed to develop an ML-based forecasting system suitable for real-time operational use, providing improved 24-h QPFs with at least six hours of lead time and evaluating performance at thresholds as high as 127 mm. These higher precipitation thresholds are especially important for flood forecasting. The post-processor was evaluated for warm-season events from 2018 to 2023 and tested on cases which occurred during the 2024 Flash Flood and Intense Rainfall Experiment (FFaIR; Trojnak and Correia Jr. 2024). The FFaIR experiment is a hydrometeorological test bed run by the Weather Prediction Center (WPC) where participants act as WPC forecasters and often test experimental tools in the forecast process.

## 2. Data and Methods

### *a. Data*

Observed precipitation data from the 24-hour QPE from the Multi-Radar Multi-Sensor (MRMS; Zhang et al. 2016) system were collected from the Iowa State University Iowa Environmental Mesonet archive (Iowa State University 2024). The MRMS blends data from multiple sources, including 146 WSR-88Ds in the CONUS and 30 radars in Canada, alongside 7,000 hourly rain gauges, yielding a 3D radar mosaic with a 1-km spatial resolution and a 2-minute temporal resolution.

The ensemble QPF was the 24-hour accumulated precipitation from the 12 UTC HREF initialized prior to convective initiation and was obtained from the National Severe Storms Laboratory archive (NOAA National Severe Storms Laboratory 2024). HREF is a ten-member ensemble that consists of members from the HRRR (High-Resolution Rapid Refresh), HRW ARW (High-Resolution Window Advanced Research Weather Research and Forecasting), HRW NSSL (High-Resolution Window National Severe Storm Laboratory), NAM CONUS Nest (North American Model Contiguous United States Nested domain), and the HRW FV3 (Putman and Lin 2007). The HRW FV3 member was not a part of the HREF until 2021 and was excluded from this study. Further details regarding the HREF members used can be found in

Table 1.

Table 1. HREF models used, along with their resolution, dynamical core, initial conditions, lateral boundary conditions, microphysics scheme, and PBL parameterization scheme.

| **Model Name** | **High-Resolution Rapid Refresh** | **High-Resolution Window ARW** | **High-Resolution Window NSSL** | **NAM CONUS Nested Domain** |
| --- | --- | --- | --- | --- |
| **Initialization Hours** | 06 UTC, 12 UTC | 00 UTC, 12 UTC | 00 UTC, 12 UTC | 00 UTC, 12 UTC |
| **Resolution** | 3.0 km | 3.2 km | 3.2 km | 3.0 km |
| **Dynamical Core** | ARW (Skamarock et al. 2005) | ARW (Skamarock et al. 2005) | ARW (Skamarock et al. 2005) | WRF-NMMB (Janjic & Gall 2012) |
| **Initial Conditions** | RAP (Benjamin et al. 2016) until 11 May 2021; HRRRDAS after | RAP | NAM | NAM |
| **Lateral Boundary Conditions** | RAP | GFS (Zhou & Juang 2023) | NAM, 6 hours prior | NAM, current run |
| **Microphysics Scheme** | Thompson (Thompson et al. 2008) | WSM6 (Hong & Lim 2006) | WSM6 | Ferrier–Aligo (Aligo et al. 2018) |
| **PBL Parameterization Scheme** | MYNN (Nakanishi & Niino 2009) | Yonsei University (Hong et al. 2006) | Mellor–Yamada–Janjic (Janjic 1994) | Mellor–Yamada–Janjic (Janjic 1994) |

Starting around 16 UTC each day, participants of the FFaIR experiment can use operational models, alongside other experimental products, such as the ML-based post-processor discussed in the present study, to create excessive rainfall outlooks (EROs) for the United States for days one to three. After the forecast day has occurred, individual EROs and EROs created by two groups of participants are subjectively evaluated by all participants relative to a practically perfect ERO product. The practically perfect is a method in which observations are smoothed to create “probabilistic observations” (Erickson et al. 2021). Experimental and operational QPFs are also evaluated using Critical Success Index (CSI) and through subjective evaluation by participants. During testing in the FFaIR experiment, the real-time HREF data were obtained from the NOMADS (NOAA Operational Model Archive and Distribution System; National Oceanic and Atmospheric Administration 2024) archive, where the HRW ARW and HRW ARW2 (real-time equivalent of HRW NSSL) are available in both 2.5-km and 5-km grid spacings, and NAM and HRRR are available on a 3-km grid.

A key component of our methodology is that the ML algorithms do not use the raw gridded precipitation fields from the HREF members. Instead, the algorithms are provided precipitation object attributes (e.g., precipitation object centroids, area, intensity). This step, which derives attributes from precipitation objects, is inherently insensitive to fine-scale variations in the underlying grid of the raw precipitation data. Given that the 2.5-km data were not expected to yield meaningful improvements regarding the object-based features, the 5-km grid spacing versions of the HRW ARW and HRW ARW2 were selected to decrease model output processing time for real-time forecasting. To maintain consistency in the plots generated, the 3-km members were coarsened to a 5-km grid using bilinear interpolation.

Environmental conditions for the MCS events consisted of 21 variables (Table 2) from the SPC mesoanalysis dataset (Bothwell et al. 2002), selected based on their relevance to extreme rainfall. The mesoanalysis data are based on the RAPid Refresh combined with a two-pass Barnes objective analysis (Barnes 1973) of surface data to provide ”pseudo-analysis” of the atmosphere on a 40 km grid (Bothwell et al. 2002). Missing values in the SPC mesoanalysis dataset (indicated by placeholders –9999 or –999.9) occasionally occurred for the surface-based convective inhibition and most-unstable convective inhibition variables (since convective inhibition is undefined if there is no CAPE). The missing values were replaced with the minimum value for each affected column, excluding the placeholders, to signify significant convective inhibition.

Table 2. SPC mesoanalysis parameter names, units, abbreviations used.

| Name | Description | Units |
|---|---|---|
| LR85 | 850 to 500 mb Lapse Rate | ºC/km |
| S5TC | Observed 500 mb temperature | ºC |
| SH38 | Shear from 300 to 850 mb | kt |
| TMPC | Surface temperature | ºC |
| DWPC | Surface dew point | ºC |
| UWND | Surface U-wind component | kt |
| VWND | Surface V-wind component | kt |
| RELH | Surface relative humidity | % |
| WDIV | Surface wind divergence | 1/s |
| RVRG | Surface relative vorticity | 1/s |
| SBCP | Surface-based CAPE | J/kg |
| SBCN | Surface-based CIN | J/kg |
| MUCP | Most unstable CAPE | J/kg |
| MUCN | Most unstable CIN | J/kg |
| U3SV | Surface to 3 km U-shear component | kt |
| V3SV | Surface to 3 km V-shear component | kt |
| U6SV | Surface to 6 km U shear component | kt |
| V6SV | Surface to 6 km V shear component | kt |
| INPW | Precipitable Water | in |
| MLCT | Cloud base temperature | ºC |
| SLCH | Surface-based LCL height | m |

## *b. Case Selection*

The process of arriving at the final ML included case identification, data pre-processing, and ML training, validation, and testing (Fig 1).

Level II composite reflectivity data from the NOAA Next Generation Radar (NOAA National Weather Service (NWS) Radar Operations Center 1991) was used to identify MCSs (as in Fig. 2a) for the period from May to October for years 2018-2023. Of the 499 MCSs identified, all but one occurred east of the Rocky Mountains.

The Method for Object-Based Diagnostic Evaluation (MODE) tool (Davis et al. 2006) was used to identify and evaluate system characteristics in the 24-h precipitation objects from the individual HREF members and the observed precipitation. MODE performs object-based verification to identify and match objects between the forecast and observed fields. MODE assigns an interest value ranging from 0 to 1 to represent the quality of the object comparisons, with 1 indicating a perfect match.

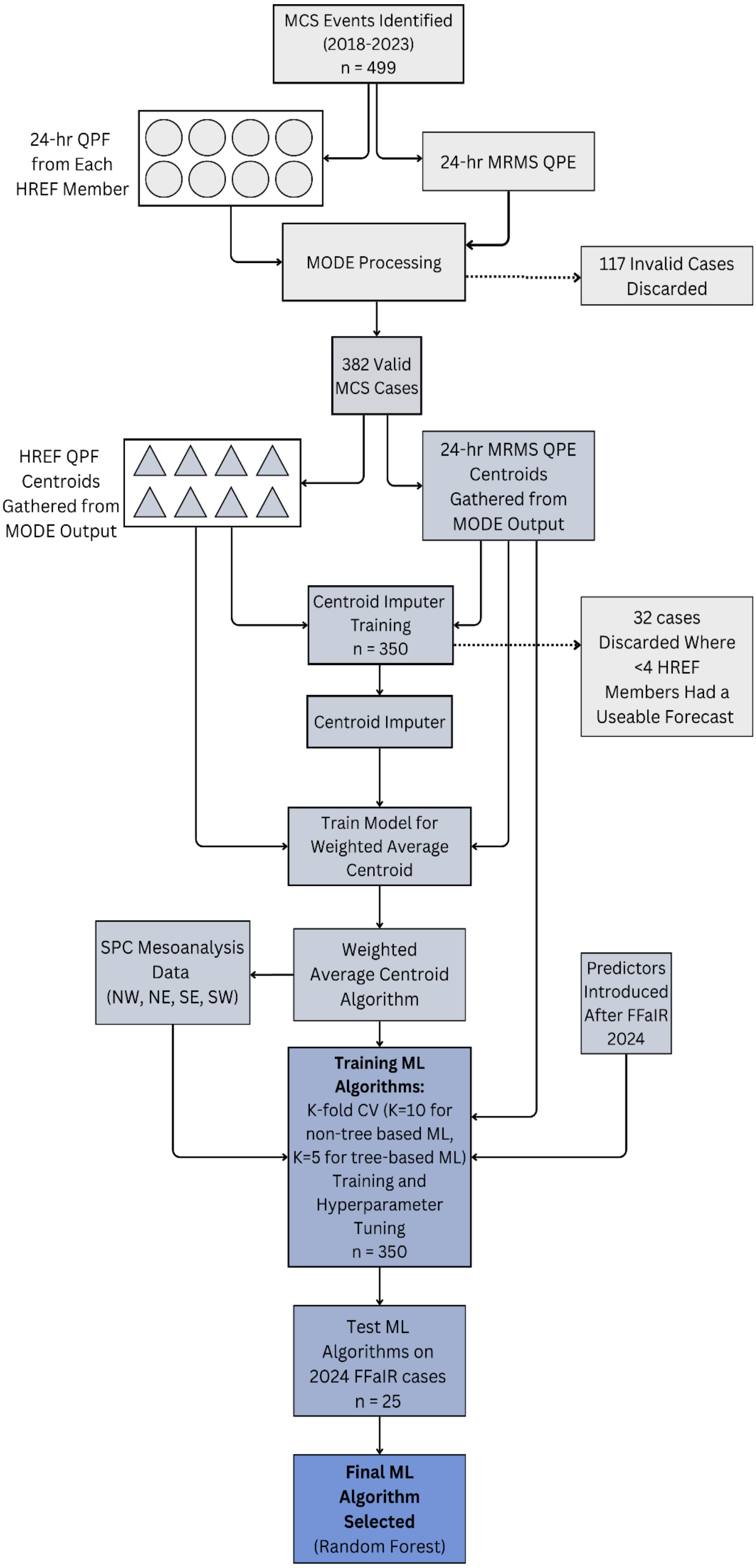

Fig. 1. Flowchart illustrating the order of operations which led to the selection of the final ML algorithm.

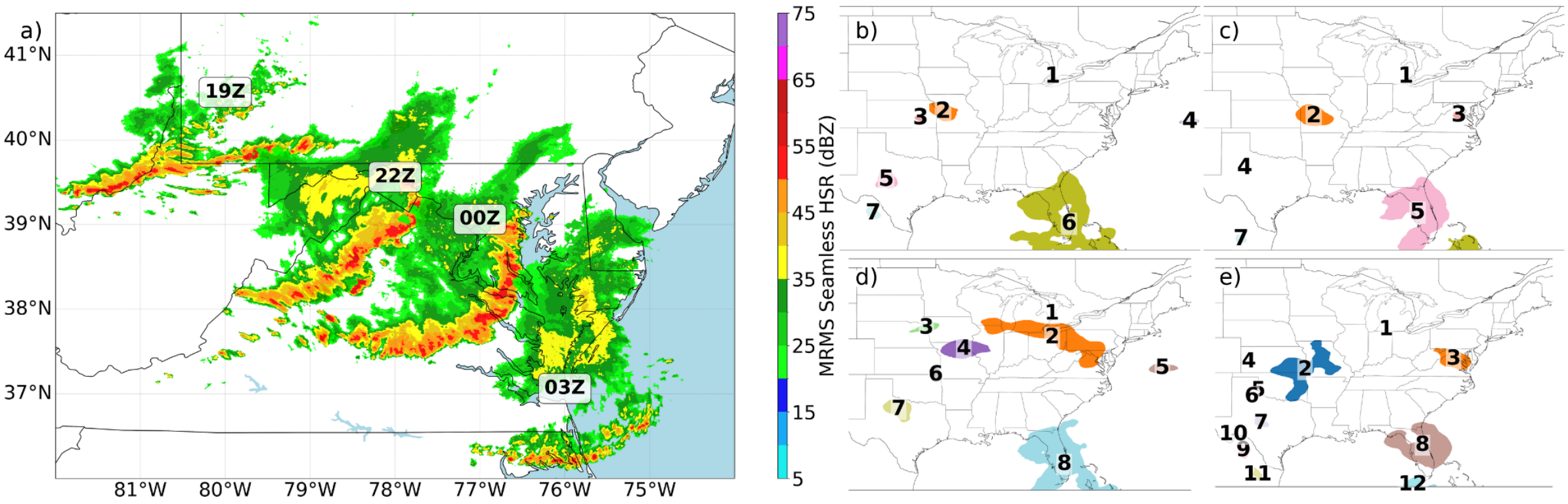

Fig. 2. a) Reflectivity showing 15 May 2018 MCS progression over time b) 12 UTC HRRR QPF objects identified by MODE and the object IDs assigned by MODE, c) same as in b, but for the 06 UTC HRRR, d) same as in b, but for the 12 UTC ARW, e) same as in b, but for the MRMS QPE.

Initial tests of MODE in its default state resulted in relatively small values (0.5 or less) of the interest function for objects that, visually, were clear matches. To more closely align the output of the MODE interest function with subjective impressions, a targeted sensitivity test was performed on a subset of cases from the dataset to fine-tune the weights within the interest function.

The sensitivity test used a subset of ten 2020 cases, representing approximately 22% of the 2020 sample. The year 2020 was selected because it contained a disproportionate number of cases in which visually clear matches received low interest values. The subset included both subjectively identified false negative matches, defined as visually clear matches with interest values <0.6, and subjectively poor matches that appropriately received interest values <0.6. Starting from the MODE default weights, selected weights were manually adjusted in varying increments, and changes in the resulting interest values were evaluated. The range of values tested for each weight were centroid_dist=[2,6], boundary_dist=[1,4], convex_hull_dist=[0,2], angle_diff=[1,4], aspect_diff=[0,5], area_ratio=[1,6], int_area_ratio=[0,2], curvature_ratio=0, complexity_ratio=0, inten_perc_ratio=[0,3], inten_perc_value=50. During early iterations, it became clear that adjustments to some weights were far more impactful than others. Therefore, three weights were left unchanged, as the subjectively identified false-negative matches in the subset could be corrected without adjusting those parameters. The weights that most strongly affected the subjective accuracy of the MODE interest values were centroid distance, area ratio, and aspect ratio difference, as shown in Table 3. This sensitivity test was not intended to produce a statistically optimized set of MODE weights. Rather, it was designed as a targeted calibration step to address clear instances where the default MODE configuration assigned low interest values to object pairs that were visually consistent with MCS matches. Once selected, the adjusted weights were held fixed and applied uniformly to the full 2018-2023 dataset and to all future MODE runs. Overall, this adjustment increased the number of usable object matches within the 2018–2023 dataset by improving agreement between subjective object matching and the MODE interest threshold. While the exact number of newly retained cases was not explicitly tracked, qualitative review indicated that the adjusted weights brought several visually clear matches above the 0.6 threshold without degrading match quality for cases outside the 2020 tuning subset

Table 3. Variables that make up the interest function within MODE, along with their weights used to calculate the interest value when comparing objects in the forecast and observed fields. The intern_perc_value weight defines the intensity threshold to be compared between two objects and ranges from 0 to 102, where 100 is the 100th percentile intensity threshold, and 101 and 102 are the intensity sum and mean, respectively.

| **Interest Function Variable Name** | **Value** |
| --- | --- |
| centroid_dist | 6 |
| boundary_dist | 1 |
| convex_hull_dist | 2 |
| angle_diff | 4 |
| aspect_diff | 5 |
| area_ratio | 6 |
| int_area_ratio | 2 |
| curvature_ratio | 0 |
| complexity_ratio | 0 |
| intern_perc_ratio | 3 |
| intern_perc_value | 50 |

In addition, precipitation thresholds were tested in 1 mm increments ranging from 6.25 mm to 20 mm. After converging on the 13.25 to 14.25 mm range, smaller increments were tested within this range, and a precipitation threshold of 13.7 mm for 24-h accumulations was determined to yield objects that best matched subjective impressions of MCS rainfall. Through stages of qualitative and quantitative review, 117 of the initial 499 cases were discarded to remove events for which MODE analysis created or matched invalid precipitation objects as follows:

- Invalid observed objects: A MODE observed object was considered invalid if it incorrectly merged multiple distinct systems into a single, excessively large object (e.g., spanning the entire Midwest when composite reflectivity did not support a single MCS of that scale). These cases were removed from the analysis.
- Forecast over-prediction: For cases where a forecast object was excessively large compared to a valid observed object (e.g., a Midwest-sized forecast vs. a state-sized observation; as in Fig. 2d), the impacted member's simulated reflectivity was reviewed. If MODE was found to have combined multiple distinct simulated systems, that member was excluded for that case.
- Forecast under-prediction: In instances where an observed object covered a large area (e.g., the state of Iowa) while the forecast object was very small (e.g., < 100 km in diameter), the simulated reflectivity was reviewed. If the model output failed to simulate the MCS, the member was excluded for that case (as in Fig. 2b).

Next, a quantitative threshold was applied to the interest values of all remaining, less extreme cases of object mismatch. A forecast-observation pair was included in the final dataset only if it achieved a MODE-calculated interest value of 0.6 or greater.

Finally, a consolidation procedure was applied to cases where MODE had incorrectly divided a single cohesive system into multiple smaller objects. Systems were considered incorrectly divided when the footprint of the pertinent precipitation object was smaller in length or width than what reflectivity supported and one or multiple much smaller objects with interest values greater than 0.6 were placed in this area instead. Values for the MODE variables were gathered for all relevant objects, and either a weighted average or a sum was calculated for each variable. The weights for the weighted average were based on the area of each individual object, with a larger weight assigned to objects with a larger area. Eleven of the attributes calculated by MODE were used in this step (Table 4). The process of filtering individual models led to different final case counts for each member of the HREF, as shown in Table 5.

Table 4. Approach to consolidate MODE output variables in the case of split objects.

| Sum | Weighted Average |
| --- | --- |
| AREA | CENTROID_LON |
| LENGTH | CENTROID_LAT |
| WIDTH | COMPLEXITY |
| INTENSITY_SUM | INTENSITY_10 |
| | INTENSITY_25 |
| | INTENSITY_50 |
| | INTENSITY_90 |

Table 5. Final case count for each member of the 12 UTC HREF.

| HREF Member Name | Case Count |
| --- | --- |
| 00 UTC HRW ARW | 291 |
| 12 UTC HRW ARW | 294 |
| 06 UTC HRRR | 262 |
| 12 UTC HRRR | 279 |
| 00 UTC NAM CONUS Nest | 283 |
| 12 UTC NAM CONUS Nest | 305 |
| 00 UTC HRW NSSL | 275 |
| 12 UTC HRW NSSL | 311 |

### *c. ML Feature Engineering, Training, Validation, and Testing*

The ML algorithms tested were Lasso (Tibshirani 1996), Ridge Regression (Hoerl and Kennard 1970), Elastic Net (Zou and Hastie 2005), XGBoost (Chen and Guestrin 2016), and Random Forest (Brieman 2001). LASSO (Least Absolute Shrinkage and Selection Operator; Tibshirani 1996) is a linear regression method that adds an L1 penalty on the coefficients of the ordinary least squares loss function. The penalty shrinks regression coefficients towards zero and drives some coefficients to exactly zero, performing both regression and variable selection. The strength of the regularization is controlled by a tuning parameter, which needs to be selected via cross-validation. LASSO is especially useful in high-dimensional settings where the number of predictors exceeds the number of samples. In these situations, the traditional estimation methods become mathematically insolvent. Additionally, LASSO is effective when the predictors are expected to be sparse, meaning that only a small subset of them significantly contributes to the outcome. However, when there are groups of highly correlated predictors, LASSO tends to select one predictor at random and discard the others, a known limitation.

Ridge regression (Hoerl and Kennard 1970) augments the least squares loss with an L2 penalty. While the L2 penalty gradually reduces coefficients towards zero, it does not bring them to zero as LASSO does, which is why Ridge does not perform variable selection. In cases of multicollinearity, Ridge regression is particularly useful for stabilizing coefficient estimates and reducing variance at the cost of some bias. The tuning parameter is again selected via cross-validation.

Elastic net (Zou and Hastie 2005) combines the L1 and L2 penalties of LASSO and ridge through a convex combination controlled by a mixing parameter, with overall regularization strength. This formulation retains the variable selection property of LASSO while keeping the ridge’s stability under multicollinearity. Both and are typically selected via cross-validation.

Random forest (Breiman 2001) is a nonparametric ensemble method that fits a large number of decision trees to bootstrap samples of the training data and averages their predictions. At each split, the algorithm considers only a random subset of predictors, which decorrelates the trees and reduces the variance relative to bagging. Random forests are useful to capture nonlinear relationships and interactions among predictors without explicit specification, and are relatively robust to outliers and irrelevant features. Some hyperparameters include the number of trees, the number of predictors sampled at each split, and the maximum tree depth or minimum node size.

XGBoost (Extreme Gradient Boosting; Chen and Guestrin 2016) is a scalable implementation of gradient-boosted decision trees. Unlike random forests, which build trees independently in parallel, gradient boosting builds trees sequentially, with each new tree fit to the residual errors of the current ensemble. XGBoost introduces several refinements over standard gradient boosting, including a regularized objective function that penalizes tree complexity, second-order gradient information, shrinkage (learning rate), column subsampling, and efficient handling of sparse data. It is known to achieve higher predictive accuracy, but has a larger hyperparameter space (e.g., learning rate, maximum depth, number of trees, subsampling rates, and regularization parameters), making careful tuning important.

Our approach required both the HREF and MRMS 24-h precipitation data to first be processed through MODE to acquire the HREF member precipitation object centroids. Individual ML algorithms were trained using centroid information from all the HREF members, to allow the ML to shape its prediction based on centroid information from the entire QPF ensemble. This method will be referred to as the ensemble method. The precipitation object centroids of the individual HREF members were then used to train a weighted average centroid.

The weighted average centroid location was predicted using the limited-memory version of the Broyden–Fletcher–Goldfarb–Shanno optimization algorithm (Zhu et al. 1997). The output of the optimization algorithm was eight optimized weight pairings for the latitude and longitude predictions of each HREF member, where,

$$\left(\hat{\beta}_1, \hat{\beta}_2\right) = arg\ min_{\beta_1, \beta_2} \Delta_n(\beta_1, \beta_2) \tag{1}$$

In Equation 1, $\Delta_n(\beta_1, \beta_2)$ is the total error of a given centroid prediction that is being minimized by the optimization algorithm and is defined as,

$$\Delta_n(\beta_1, \beta_2) = \frac{1}{n} \sum_{i=1}^{n} d_{GC}\left(\left(y_i^1, y_i^2\right), \left(\sum_{j=1}^{8} \beta_{1j} z_{ij}^1, \sum_{j=1}^{8} \beta_{2j} z_{ij}^2\right)\right). \tag{2}$$

In Equation 2, $d_{GC}$ is the great circle distance, $\left(y_i^1, y_i^2\right)$ is the actual centroid location (latitude and longitude, respectively), and $z_i^1, z_i^2$ are the sets of HREF member centroid latitudes and longitudes, respectively, for the ith precipitation event (350 total events). $\left(\sum_{j=1}^{8} \beta_{1j} z_{ij}^1, \sum_{j=1}^{8} \beta_{2j} z_{ij}^2\right)$ is the ensemble mean centroid location prediction. The weights from Equation 1 are then applied to each of the centroid predictions from the individual HREF members to calculate the weighted average centroid $\left(\sum_{j=1}^{8} \hat{\beta}_{1j} z_{ij}^1, \sum_{j=1}^{8} \hat{\beta}_{2j} z_{ij}^2\right)$.

There were only 170 cases in which precipitation objects were identified and centroids could be calculated for all eight HREF members. Because the weighted average centroid calculation required a centroid prediction from every HREF member, missing predictions were filled using multivariate iterative imputation, a procedure which is conceptually analogous to Multivariate Imputation by Chained Equations (van Buuren and Groothuis-Oudshoorn 2011). Rather than reducing our dataset to 170 cases, an imputer allowed us to maximize the amount of data provided to the ML algorithms, as their performance generally improves with larger datasets and increased sample size. Cases were discarded when fewer than four HREF members had a centroid prediction to limit reliance on the imputer, bringing the number of cases used for the analysis to 350.

In the multivariate iterative imputation approach, each missing HREF prediction was treated as the response variable, and the remaining HREF predictions are covariates in a regression problem. The missing values are replaced by the centroid predictions from the imputer. The procedure cycles through the incomplete features in a round-robin fashion, updating their imputed values at each pass, and repeats this until the imputations stabilize across successive iterations. The method initializes the missing entries using the column means, and features were imputed starting from the member which had the smallest number of missing predictions across the entire dataset to ensure that members with the most observed information informed the imputation of those with the least. A Bayesian ridge regression was used as the per-feature estimator, providing regularization that mitigates instability when predictors are strongly collinear, as is typical among related forecast variables. Iteration continued until the maximum relative change between consecutive imputations fell below $10^{-3}$. Imputation was restricted to the forecast variables, ensuring that no observational information entered the imputed values and thereby preserving the separation between predictors and the prediction target.

The application of a weighted average centroid prediction implicitly assumes that the centroid predictions from the individual HREF members lie around the observed centroid (the true centroid is within the convex hull of HREF member centroid predictions). This assumption is reasonable given prior analysis of the same dataset of HREF predictions that showed the HREF member centroids to be generally dispersed in all directions surrounding the observed centroid (Gallus et al. 2025). When the assumption is true, the weighted average centroid is expected to be closer to the observed centroid relative to any individual HREF member. In instances where this assumption is not true, like when HREF member centroid predictions all have errors in the same direction and are thus over-confident, the weighted average centroid should not be expected to have a lower displacement error than the individual HREF member centroid predictions (there will be some members with more accurate centroid predictions for these cases). Despite this assumption not always being true (true in 44% of cases within the training set and 35% of cases in the test set), the weighted average centroid was found to have lower displacement error than any individual HREF member, on average. The weighted average centroid served as a “first-guess” to where the system would be observed.

SPC mesoanalysis data were then gathered around the weighted average centroid. This was done instead of gathering the mesoanalysis data around the centroids of each of the eight individual HREF members because variations in the data from those eight regions would be small, as there would be substantial overlap, and the weighted average centroid was generally closer to the observed centroid than the centroid of any individual HREF member. The mesoanalysis data gathered around the weighted average centroid was then used in the training of a new ML algorithm that further adjusted the centroid prediction and produced the final ML centroid prediction. This final ML adjustment step allowed the final centroid prediction to fall outside of the convex hull of HREF member predictions if the algorithm determined this to be the best forecast.

Thus, in summary the final set of predictors provided to the machine learning algorithms were:

- MODE output variables: CENTROID_LON and CENTROID_LAT
- SPC mesoanalysis parameters: The area-weighted average of the northeast, northwest, southeast, and southwest sectors of the SPC mesoanalysis data for the 21 parameters shown in Table 1.
- The weighted average latitude and longitude
- Two simple binary indicators: one that denoted if a given case occurred during June-August, and another that indicated the HRRR’s switch from RAP to HRRRDAS (HRRR Data Assimilation System; Dowell et al. 2022) for its ICs beginning in May of 2021.

- The summer indicator was introduced as average MCS centroids exhibited a northward shift during June-August relative to May and September (Fig. 3), which supports the findings of prior work (Feng et al. 2019)
- The indicator for the HRRR update was introduced as Gallus et al. (2025) found differences in errors between the HRRR before and after this change.
- A predictor that indicated the day of the year for a given case.

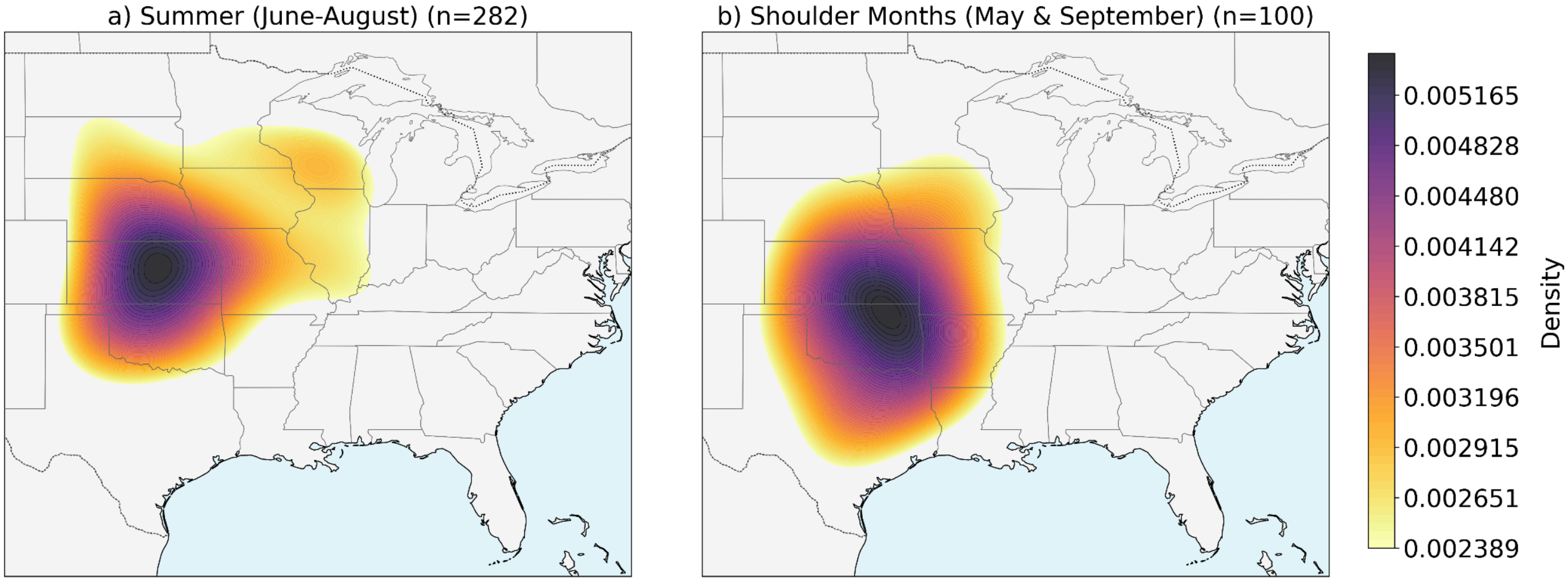

Fig. 3. Kernel Density Estimation illustrating the most frequently observed MCS centroids during, a) the summer months (June-August) and b) the shoulder months (May and September).

The performance of the machine learning algorithms was evaluated through two complementary experimental designs. The first was a repeated random subsampling cross-validation study using May–October cases from 2018–2023 to evaluate ML performance on a dataset representative of the period in which the ML post-processor would be run if implemented in an operational setting. Fifty independent replications were performed and within each replication, the dataset was randomly partitioned into a training set (80%) and a held-out test set (20%). Hyperparameter tuning was carried out on the training partition via K-fold cross-validation, with $K=10$ for LASSO, Ridge, and Elastic Net, and $K=5$ for Random Forest and XGBoost. The smaller fold count for the tree-based ensembles reflects their higher per-fit computational cost. Using the selected hyperparameters, each algorithm was refit on the full training partition, and the average displacement error was computed from its predictions on the corresponding test set. The final performance metric for each algorithm was the mean of the average displacement errors across the fifty replications.

The second experimental design evaluated ML performance on a dataset of cases which occurred during the peak of summer, June to August, to align with the months during which FFaIR takes place. Here, the entire 2018–2023 record served as the training set, and the 2024 FFaIR data served as the test set. Hyperparameter tuning followed the same K-fold cross-validation protocol applied to the training set, and algorithms were compared using the average displacement error of their predictions on the 2024 FFaIR data.

These two designs are complementary. The cross-validation study characterizes average predictive skill across the 2018–2023 climatology and is agnostic to the particular conditions of any single year. The second design, in contrast, evaluates each algorithm under a strict temporal hold-out, thereby providing a more realistic estimate of forward-looking performance in which the training and evaluation periods do not overlap.

## *d. Methods for Producing and Evaluating Forecasts for FFaIR 2024*

### 1) PRODUCTION OF POST-PROCESSED QPF, PROBABILITY MATCHED MEAN FORECASTS, AND PROBABILITY OF EXCEEDANCE FORECASTS

The QPFs from all eight HREF members were adjusted so that the centroids of their precipitation objects matched the location of the ML-predicted centroid. After shifting the individual members, a probability-matched mean (PMM) was created following the methods outlined in Ebert (2001) and Clark (2017). Unlike a simple mean, which tends to smooth out these extremes, PMM maintains the spatial pattern of the mean field and the intensity of extreme values, resulting in a more representative depiction of the ensemble’s variability (Ebert 2001; Clark 2017). Probability of exceedance forecast (PoE) graphics were created using five thresholds: 0.5 inch (12.7 mm), 1 inch (25.4 mm), 2 inches (50.8 mm), 3 inches (76.2 mm), and 5 inches (127 mm). These thresholds were selected because, excluding the 0.5-inch threshold, they are the same thresholds used for all forecast products supplied to the FFaIR experiment participants. The 0.5-inch threshold was included to represent an additional lower threshold that is evaluated for the PMM forecasts. The PoE for any given threshold was created by analyzing every grid point within the domain and determining how many of the eight members forecasted rain exceeding that threshold. To improve interpretability and reduce grid-scale noise, a Gaussian filter ($\sigma = 2$) was applied to the 5-km PoEs to make them similar to other graphics used in FFaIR.

### 2) Evaluation of Centroid Predictions, Probability of Exceedance Forecasts, and Probability Matched Means

The average displacement error of each HREF member precipitation centroid and the ML predicted centroid was computed for all events. To gain additional insight, the performance spread of the HREF ensemble centroid predictions was analyzed on a case-by-case basis, and the displacement error for each of the eight HREF members was calculated for every case. For each individual case, these errors were then sorted to identify the best (lowest error) to the worst (highest error) member (ranks 1-8). The average displacement error for each rank was then computed by averaging these ranked errors across all events.

PoEs were evaluated using reliability, which was calculated using the same forecast probability intervals as the PoEs (0%–12.5%, 12.5%–25%, 25%–37.5%, 37.5%–50%, 50%–62.5%, 62.5%–75%, 75%–87.5%, 87.5%–100%). Reliability is depicted with a diagram that represents the conditional distribution of observed events, given forecasted probability for an event (Wilks 1995). In the present study, the event was exceedance of one of the five rainfall thresholds. Perfect reliability occurs when the data is along the 1:1 line, while data falling to the right of the 1:1 line indicate overforecasting and data falling to the left of the 1:1 line indicate underforecasting. To quantify the errors relative to the 1:1 line, mean absolute deviation of reliability ($MAD_{Rel}$; Hugeback et al. 2023) was calculated at each precipitation threshold (Eq. 3). A value of zero indicated a model that perfectly aligned with the 1:1 line, and a value greater than zero indicated a model whose probabilities were either higher or lower than what was observed.

$$MAD_{Rel} = \frac{\sum_{i=1}^{N} |(F_i - P_i)|}{N} \tag{3}$$

In Eq. 3, $F_i$ is the relative frequency of occurrence of observed events given a forecasted probability within intervals (i…N), and $P_i$ is the relative frequency of occurrence of a perfect forecast (equal to the forecast probability).

The PMMs were evaluated using the Critical Success Index (CSI) (Schaefer 1990) because it is the primary metric used for the FFaIR experiment. The CSI equation is defined as,

$$CSI = \frac{H}{H + FA + M} \tag{4}$$

where H (hits) is the number of grid points where rain was correctly forecast to exceed a threshold, FA (false alarms) is the number of grid points where rain was forecast to exceed the threshold but that did not occur, and M (misses) is the number of grid points where rain was not forecast to exceed the threshold, and rainfall did exceed it. This evaluation was performed for six precipitation thresholds: 0.5 inch (12.7 mm), 1 inch (25.4 mm), 2 inches (50.8 mm), 3 inches (76.2 mm), 4 inches (101.6 mm), and 5 inches (127 mm). The verification domain for the PMM forecasts was centered on the ML-adjusted centroid, and CSIs were calculated only for the precipitation that fell within this domain. The domain size ranged from 1000 x 1000 km to 1700 x 1700 km, depending on the size of the 24-hour QPF swath for the MCS of interest. These domain sizes were selected with the purpose of ensuring that the entire 24-hour QPF footprint was included, while minimizing the inclusion of any non-convective precipitation such as tropical rainfall. The Wilcoxon signed-rank test was used to determine whether the difference in CSIs of the HREF PMMs and ML PMMs were statistically significant. Additionally, we use the Benjamini-Hochberg (BH) adjustment to modify p-values to account for the fact that conducting multiple statistical tests inflates the probability of false positives (Type I errors), ensuring the proportion of false positives among all significant findings is limited.

## 3. Results

### *a. Cross-Validation Set Results for ML Algorithms*

With just one exception, the 12 UTC HREF members have the highest weights for both latitude and longitude of the predicted precipitation centroid (Fig. 4). This aligns with the fact that the 12 UTC HREF members, on average, had lower displacement errors than their time-lagged counterparts (Table 6).

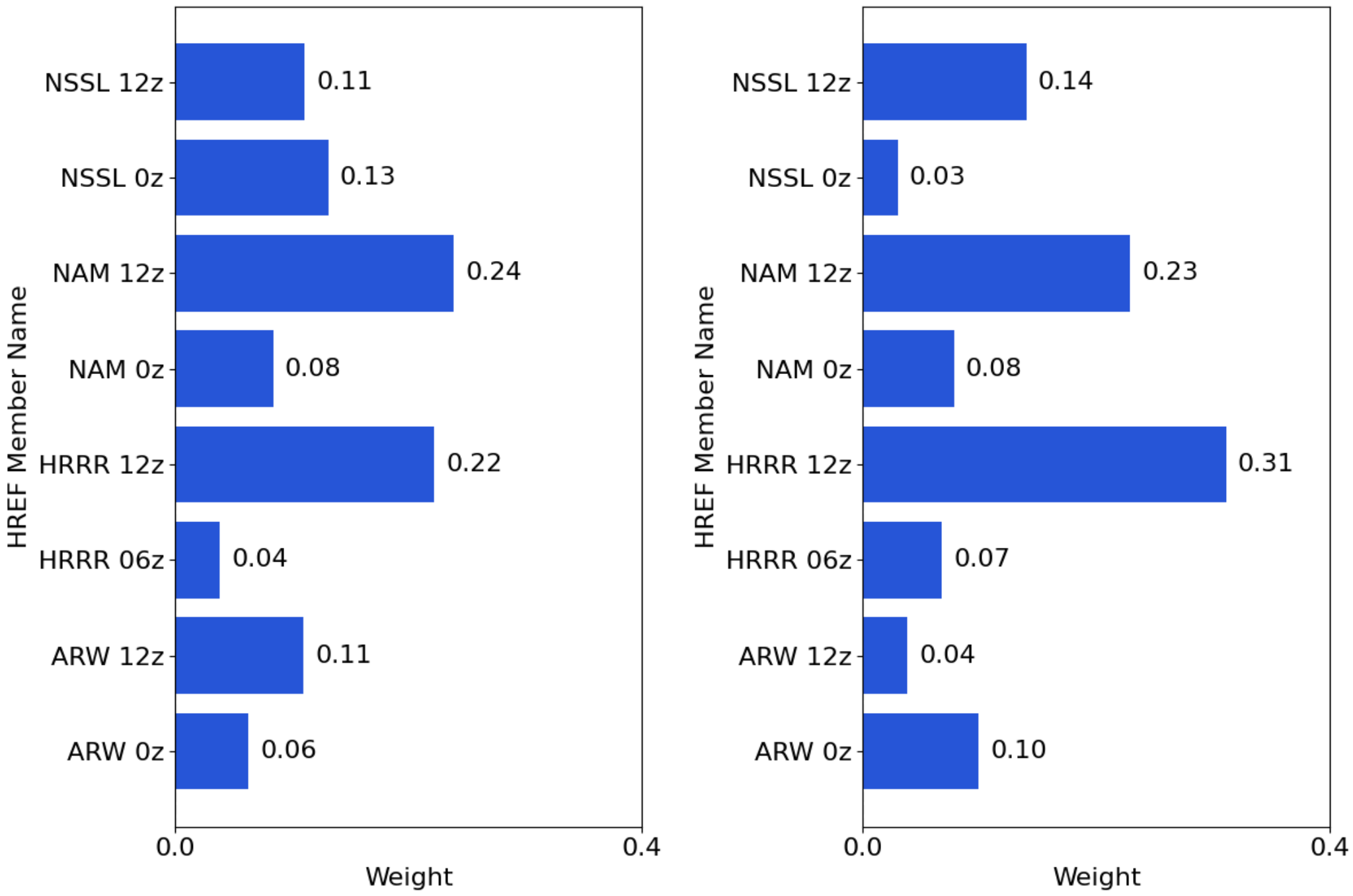

Fig. 4. HREF member weights for the weighted average latitude (left) and longitude (right) ML computation.

The lower displacement errors found for the 12 UTC HREF members should be expected as MCSs tend to start in the late afternoon or evening. Therefore, runs initialized at 12 UTC would start much closer to the beginning of any given precipitation event than the prior 00 UTC run. The ensemble mean shown in Table 6 is the displacement error that results from taking an average of all eight HREF member centroids, including the time-lagged members. Because the 12 UTC HREF members had lower average displacement errors relative to time-lagged members, the displacement error was also calculated for an ensemble mean that only included the centroids of the four HREF members initialized at 12 UTC, shown as "Ensemble Mean (12 UTC only)" in Table 6. Despite the 12 UTC members having the lowest individual displacement errors, the ensemble mean centroid with all HREF members had a lower average displacement error than the 12 UTC ensemble mean centroid (Table 6). All HREF members had average displacement errors that were larger than the average displacement error of the ensemble mean centroid. These results align with other studies that show an ensemble mean tends to perform better than any of the individual members of an ensemble (Krishnamurti et al. 1999; Ebert 2001; Hagedorn et al. 2005; Casanova and Ahrens 2009; Surcel et al. 2014). In the cross-validation set, the best-performing ML algorithm yielded 22% and 3% improvements over the HREF member with the lowest average displacement error and the ensemble mean, respectively.

Table 6. Cross-validation study (cases that occurred from 2018-2023) average displacement errors ML algorithms, HREF members, and two simple ensemble average centroids. “Ensemble Mean” is the centroid that results from taking the mean of all eight HREF member centroid predictions for a given case. “Ensemble Mean (12 UTC only)” is the centroid that results from taking the mean of the centroids from the four HREF members initialized at 12 UTC.

| Model Name | Displacement Error |
| --- | --- |
| Elastic net | 100.1 km |
| Lasso | 100.1 km |
| Ensemble Mean | 103.5 km |
| Ridge | 106.7 km |
| XGBoost | 107.0 km |
| Ensemble Mean (12 UTC only) | 110.0 km |
| Random Forest | 112.4 km |
| 12 UTC NSSL | 129.6 km |
| 12 UTC HRRR | 131.3 km |
| 12 UTC ARW | 134.9 km |
| 12 UTC NAM | 134.9 km |
| 00 UTC ARW | 156.9 km |
| 06 UTC HRRR | 165.5 km |
| 00 UTC NSSL | 170.8 km |
| 00 UTC NAM | 174.4 km |

## *b. The Flash Flood and Intense Rainfall (FFaIR) Experiment*

FFaIR is a 5-week testbed from June to early August during which tools used to forecast extreme rainfall can be subjectively and objectively evaluated. Although the experiment is only five weeks long, it spans two months due to off-weeks. To gather more cases, the ML postprocessor was also run during the off-weeks of the FFaIR experiment. This two-month period will be referred to as the *FFaIR period*. Throughout the experiment, an earlier version of the ML post-processor was used to make forecast adjustments for 25 MCSs. The results of this section will focus on the performance of the final version of the ML post-processor.

### 1) FFaIR Object-based Verification

The Random Forest had a displacement error that was 10 km less than the ensemble mean (~7% better than the ensemble mean), and 19 km less than the most accurate HREF member (a 12% improvement) for the 2024 FFaIR cases (Table 7).

Table 7. Average displacement errors of centroid predictions from ML algorithms best three HREF members, an ensemble mean centroid, and weighted average centroids for cases that occurred during the 2024 FFaIR Period.

| Model Name | Displacement Error |
| --- | --- |
| Random Forest | 137 km |
| Weighted Average | 144 km |
| Ensemble Mean | 147 km |
| Lasso | 145 km |
| 12 UTC ARW | 156 km |
| 06 UTC HRRR | 166 km |
| 12 UTC NAM | 169 km |

While the average displacement error of the ML centroid is lower than the average error of any single HREF member, it was rarely the most accurate centroid prediction for a specific event. For each case, there were typically one to two HREF centroid predictions that were more accurate than the ML prediction. This is to be expected, as ML models must balance bias and variance to maximize to be generalizable to unseen data.

In addition to displacement errors, four other object-based errors were analyzed: intersection over union, percentage overlap, area, and eccentricity. We evaluate these object-based metrics at six different precipitation intensity thresholds to gather a clearer understanding of how the overall structure of the PMM precipitation footprint was altered by making the ML adjustments to the HREF members. The selection of the five percentile thresholds (10th, 25th, 50th, 75th, and 90th percentile precipitation thresholds) was due to their alignment with the intensity thresholds output by MODE. The 13.7 mm threshold was included since it was the threshold used in MODE to define MCS precipitation objects.

Intersection over union (IoU) measures how much the forecast precipitation object overlaps with the observed precipitation object relative to the combined footprint of the two objects, counting the overlapping area only once. IoU ranges from zero to one, with one being the best value. For all thresholds the average and median IoUs of the ML PMMs were slightly less than that of the HREF PMMs (Fig. 5a). The same is true for the average and median IoUs of the 12 UTC and 00 UTC members except at the 25th percentile, where the median IoU of the 00 UTC members was slightly improved after ML adjustment. The average percentage overlap of the ML PMMs with MRMS was less than that of the HREF PMMs at all thresholds (Fig. 5b).

The average and median areas of the ML PMM were slightly closer to the MRMS average and median areas than that of the HREF PMMs at the 13.7 mm threshold and the 75th percentile precipitation threshold. Bhattacharyya distance (Bhattacharyya 1943) was used to measure the similarity between each forecast distribution and the observed (MRMS) distribution for both area and eccentricity (lower values indicate more similarity). For the ML PMM, the Bhattacharyya distance was smaller than the HREF PMM at all but the 10th and 90th percentile thresholds (Fig. 5c). At most thresholds, the ML adjustments decreased the area of the PMM (the resultant ML PMM had a smaller area than the HREF PMM), which appears to align with intuition. By shifting every HREF member to the same centroid, the QPF footprints of each member are stacked, becoming concentrated on that single point rather than scattered across the domain. This results in a more condensed ensemble mean footprint which is then used as the basis for constructing the PMM.

For eccentricity, which represents the shape of an object (zero is a very elongated object and one is a very circular object), average values for the ML PMM were closer to MRMS than the HREF PMM at all but the lowest three precipitation thresholds. At the 13.7 mm threshold, the ML adjustments made the PMMs more eccentric than the HREF PMMs, thus not agreeing as well with observations, but the Bhattacharyya distance was decreased, indicating the distribution of the ML PMMs’ eccentricities was more similar to that of the MRMS. At the 50th percentile the opposite was true. Overall, improvements in these four additional object-based metrics were limited, as might be expected, as the centroid location is the only adjustment made to the HREF member QPFs by the ML algorithm.

Eccentricity represents the shape of an object (zero is a very elongated object and one is a very circular object). Average values of eccentricity for the ML PMMs were closer to MRMS than the HREF PMMs at all but the lowest three precipitation thresholds. At the 13.7 mm threshold, the ML adjustments made the PMMs more eccentric than the HREF PMMs, thus not agreeing as well with observations, but the Bhattacharyya distance was decreased, indicating the distribution of the ML PMMs’ eccentricities was more similar to that of the MRMS (Fig. 5d). At the 50th percentile the opposite was true. Overall, improvements in these four additional object-based metrics were limited, as might be expected, as moving the centroid location is the only adjustment made to the HREF member QPFs by the ML algorithm.

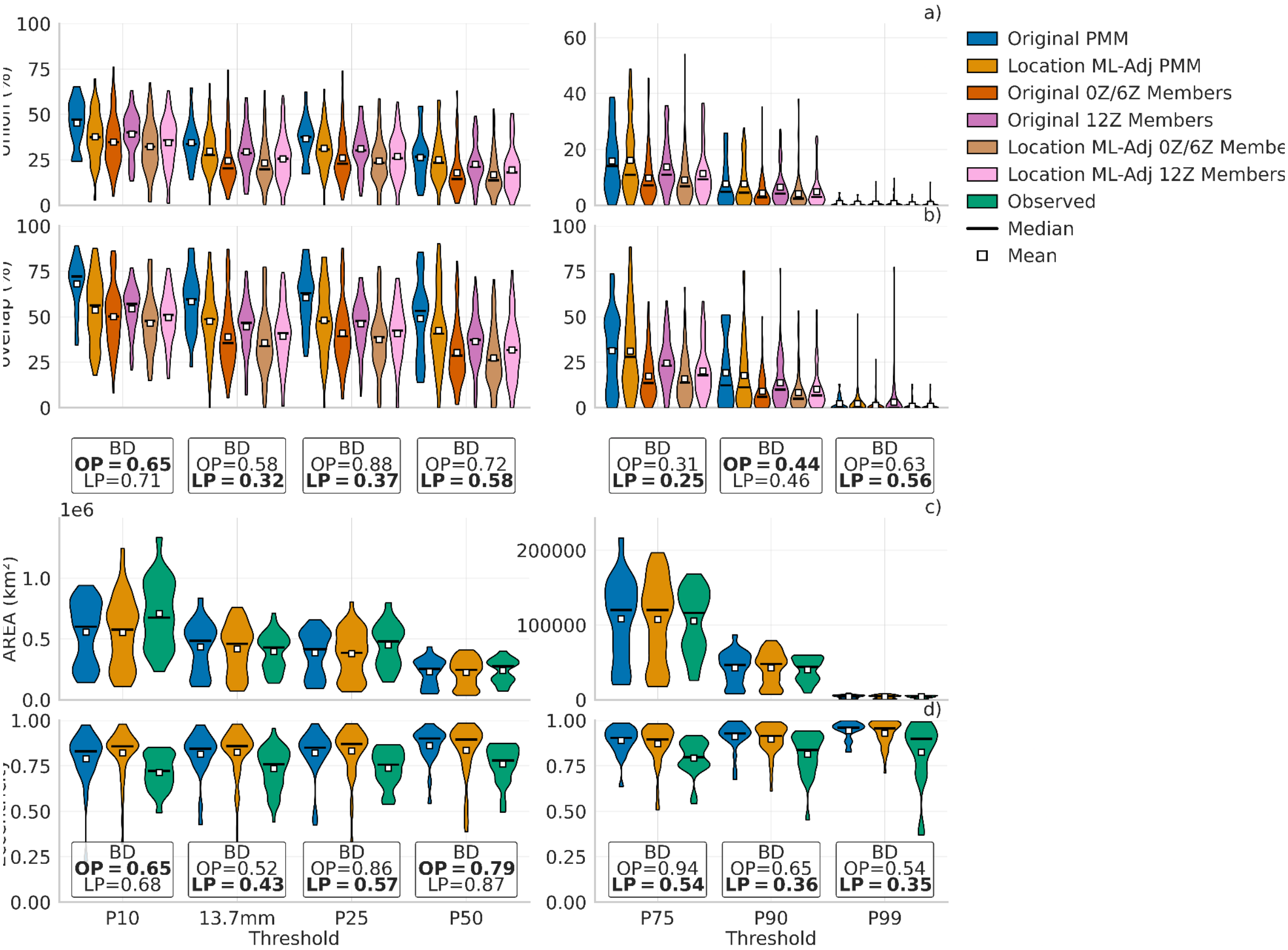

Fig. 5. Comparison of PMM precipitation-object metrics for the original HREF and ML-adjusted HREF forecasts during 2024. Panels show a) intersection over union, b) observed-object overlap, c)

object area, and d) eccentricity for objects defined using percentile-based precipitation thresholds, with the fixed 13.7 mm threshold included between P10 and P25 to represent the threshold used for MODE object creation. Violins represent the time-lagged HREF members (purple), 12 UTC HREF members (light purple), time-lagged HREF members after ML adjustment (gray), 12 UTC HREF members after ML adjustment (white), HREF PMMs (blue), ML-adjusted HREF PMMs (orange), observed MRMS (green). Black horizontal lines indicate medians, white squares indicate means, and Bhattacharyya distance (BD) shows distributional similarity to the observed objects for area and eccentricity, where smaller values indicate greater similarity (OP = Original HREF PMM, LP= ML PMM).

Forecasts with improved centroid displacement errors but unimproved overlap with observations may seem contradictory, but further analysis explains this mismatch. For any given case, one or two HREF members may already have centroid locations that are more accurate than the ML-predicted centroid. Therefore, shifting every HREF member to the ML-predicted centroid can degrade some individual members. More importantly, even when the ML adjustment substantially improves the forecast of the centroid location determined by MODE, there is no guarantee that it will improve the overlap between the forecast QPF footprint and the observed QPE footprint at a specific precipitation threshold.

This occurs because the MODE centroid represents the center of mass of the full forecast object, not necessarily the center of the threshold-specific precipitation footprint being evaluated. In many cases, the MODE centroid is displaced from the highest precipitation core because of the object’s asymmetric, curved, scattered, or discontinuous structure. As shown in Figure 6, the 00 UTC NAM centroid becomes less representative of the threshold-specific QPF footprints as the threshold increases. Although the forecast and observed MODE centroids suggested the need for a primarily southward shift with a slight westward adjustment, that centroid-based adjustment was not the displacement that would maximize QPF–QPE overlap at the thresholds shown. For example, at the 0.5-in and 13.7-mm thresholds, the forecast footprint required only a slight eastward shift to better align with the observed footprint.

For this case, the ML-predicted centroid was much closer to the observed MODE centroid than the original 00 UTC NAM centroid, as shown in Figure 7. However, at the 2-in threshold, applying the ML-based centroid shift decreased the overlap between the forecast and observed precipitation footprints (Fig. 7b). This demonstrates that improvements in full-object centroid displacement can be decoupled from improvements in threshold-specific footprint overlap. As the precipitation threshold increases, the footprint becomes smaller, more discontinuous, and more sensitive to errors in the placement of individual precipitation cores. These characteristics limit the ability of a single centroid adjustment to correct the spatial errors at all precipitation thresholds.

### 2) FFaIR PMM and PoE Evaluation Results

The ML PoEs were more reliable than the HREF PoEs at all but the two highest precipitation thresholds, where the HREF PoEs had lower $MAD_{Rel}$ values (Fig. 8). However, it must be noted that the sample of points reaching this threshold is small. Less than 30,000 points reach the 3-inch threshold and less than 8,000 each the 5-inch threshold compared to more than 200,000 points at the 0.5-inch and 1-inch thresholds.

It is well established that evaluating CAMs using point-to-point metrics such as CSI can result in a double penalty, and models with superior object-based performance may exhibit inferior point-to-point skill (Done et al. 2004; Ebert et al. 2013; Newman et al. 2019). Because FFaIR uses CSI for evaluation, CSI results are also included in this study. To reduce the double-penalty, an additional CSI was calculated after applying a 20-km neighborhood maximum to the forecast and observed exceedance fields, following the neighborhood-maximum framework of Schwarz et al. (2017) and similar in motivation to prior neighborhood-based verification approaches (Mittermaier 2014; English et al. 2021;

James et al. 2022). The average CSIs of the ML PMMs were lower than those of the HREF PMMs at all but the 1-inch and 2-inch thresholds, but the median ML PMM CSI was lower than the median HREF PMM CSI at the 1-inch threshold (Fig. 9a). It appears that at the 1-inch threshold, the mean CSI of the ML PMMs was skewed upward due to slightly larger maximum values. For the neighborhood maximum CSIs, the mean ML PMM CSIs are higher than those of the HREF PMMs at the 2-inch and 3-inch thresholds, and the median CSI at the 3-inch threshold is larger than that of the HREF PMM median CSI (Fig. 9b). For both the regular CSIs and the CSIs calculated using the neighborhood maximum method, the 0.5-inch threshold differences were the only instance of statistically significant CSI differences (Fig. 9). The largest difference between the standard CSIs and the CSIs calculated using the neighborhood maximum method was the increase in the magnitude of the CSIs, which is the expected outcome of this method.

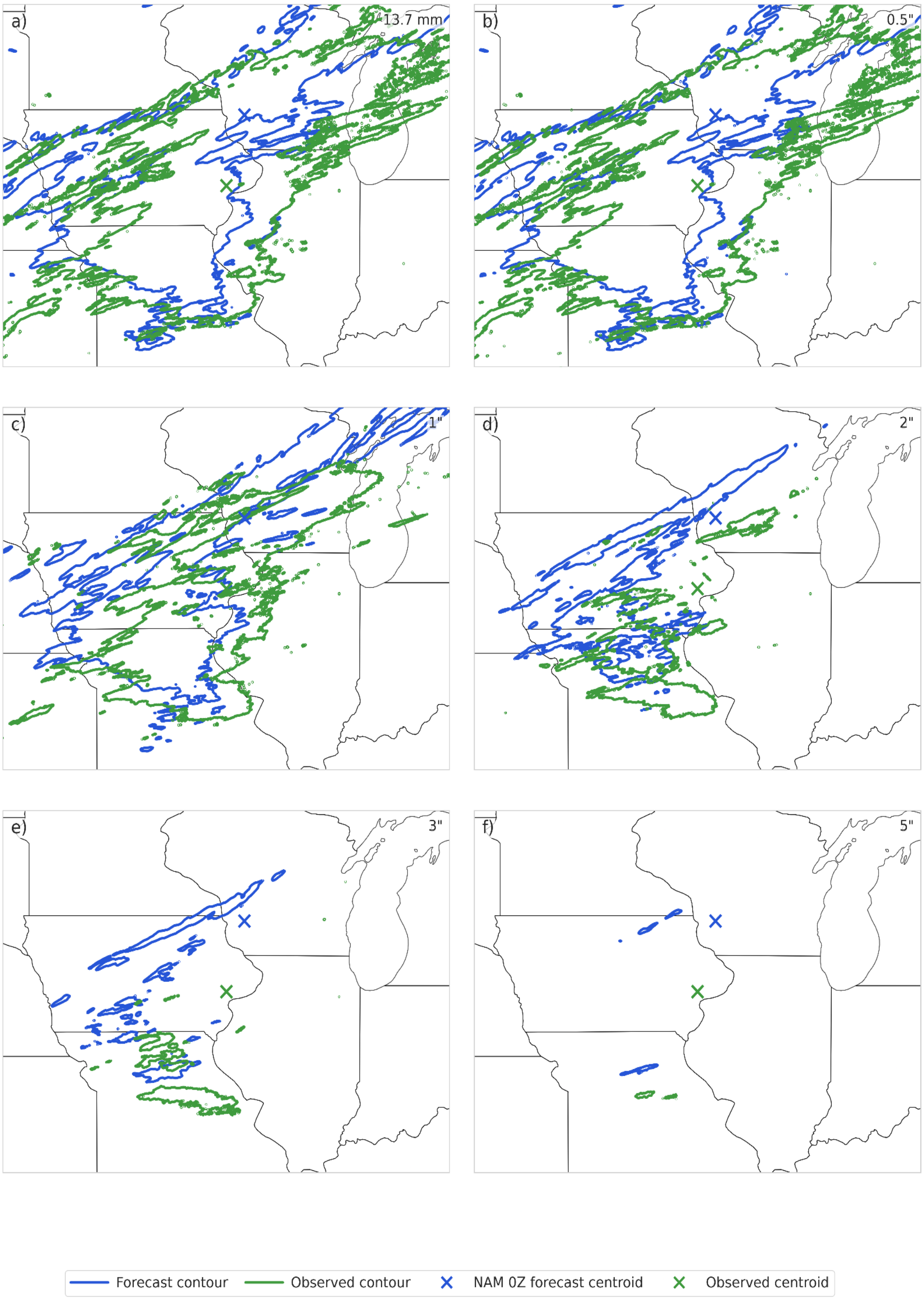

Fig. 6. 02 July 2024 MCS where crosses represent the centroid output by MODE for the QPE (green) and 00 UTC NAM (blue) and contours represent the 00 UTC NAM 24-h QPF footprint (blue) and 24-h QPE footprint (orange) at the a) 13.7 mm threshold, b) 0.5-inch threshold, c) 1-inch threshold, d) 2-in threshold, e) 3-in threshold, and f) 5-in threshold.

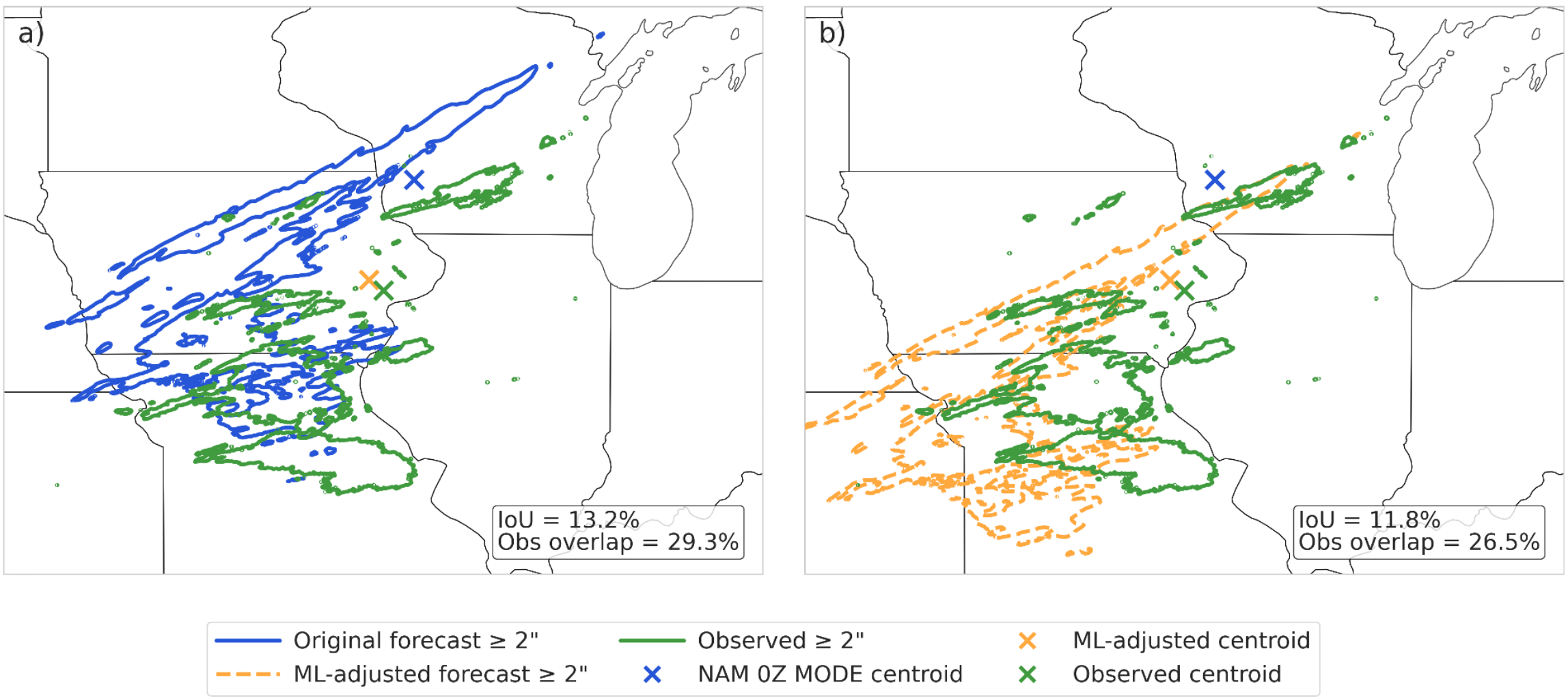

Fig. 7. Contoured QPF footprint above two inches for the 02 July 2024 MCS, where a) shows the contoured 00 UTC NAM QPF footprint in blue, the QPE in green, and crosses represent the centroids of the QPE (green), 00 UTC NAM (blue), and the ML centroid (orange), and b) shows the ML-adjusted 00 UTC NAM QPF footprint in orange, the QPE in green, and crosses represent the centroids of the QPE (green), 00 UTC NAM (blue), and the ML centroid (orange). Values for IoU and percentage overlap of the forecast object with the observed are shown in the bottom right corner of each.

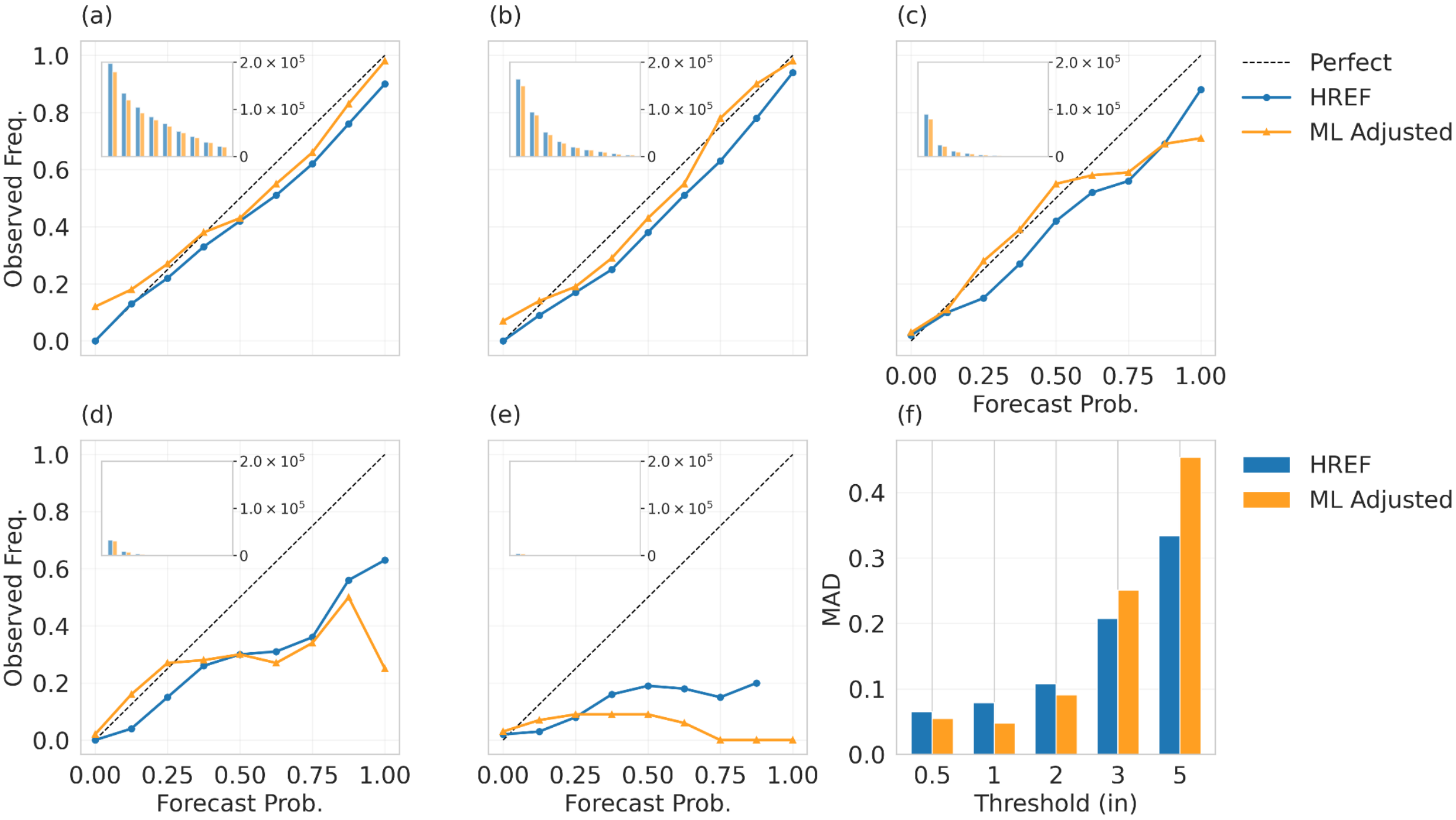

Fig. 8. Reliability diagrams for a) 0.5-inch, b) 1-inch, c) 2-inch, d) 3-inch, e) 5-inch precipitation thresholds, and f) $MAD_{Rel}$ values for the HREF PoEs and ML PoEs. Curves on each reliability

diagram depict the reliability of the HREF (blue line with squares) and the ML-adjusted HREF (orange line with triangles). The histogram shows the number of observed points in each of the bins.

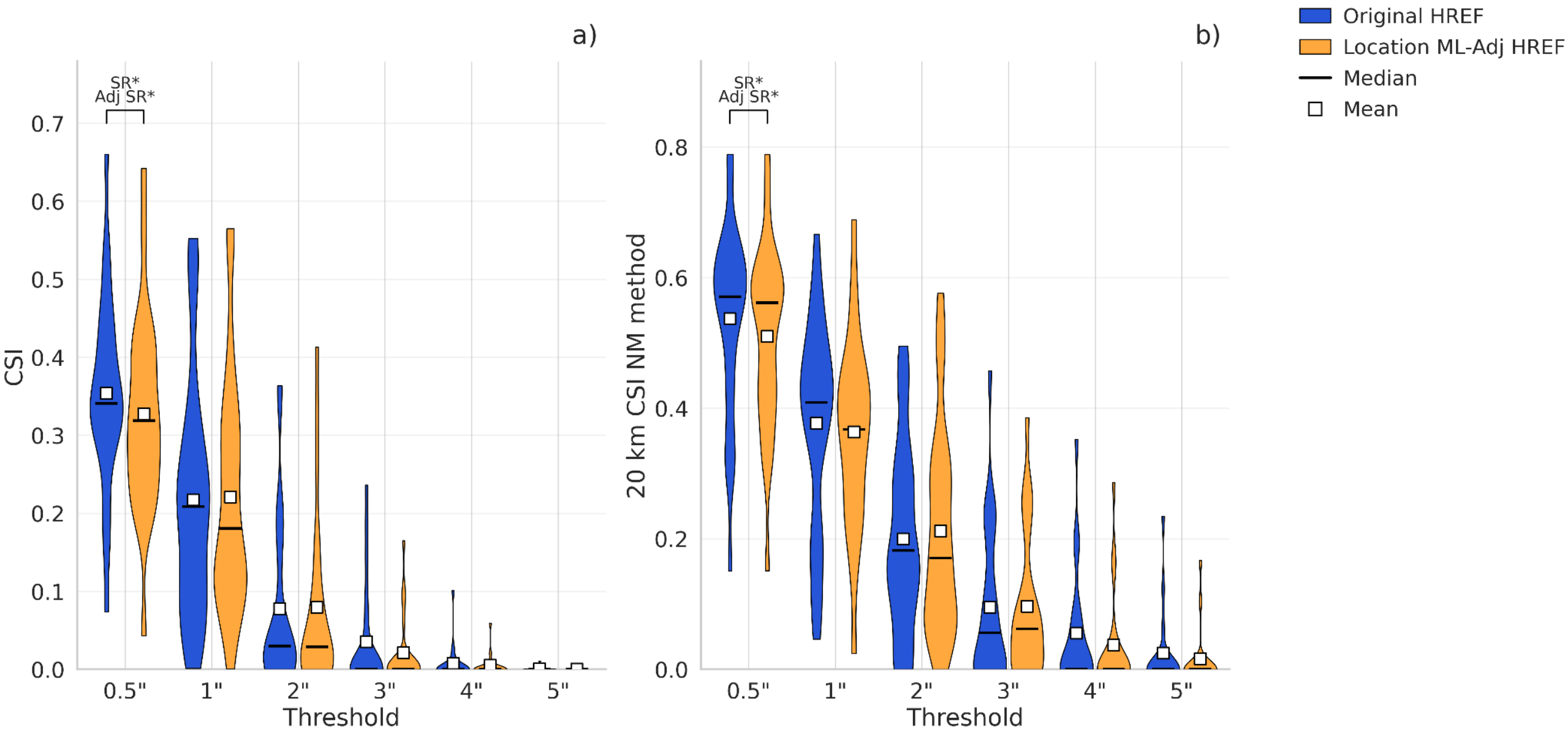

Fig. 9. Comparison of a) HREF PMM (blue violins) and ML PMM CSIs (orange violins) and b) HREF PMM and ML PMM neighborhood maximum CSIs. Also shown are the results of Wilcoxon signed-rank tests (SR) evaluating the differences in CSI of the HREF and ML PMMs at each threshold. Only instances of statistical significance ($p<0.05$) are shown (indicated with brackets). Adj SR indicates the results of the Wilcoxon signed-rank test after p-values were adjusted using the Benjamini-Hocheberg procedure.

The ML was trained explicitly to minimize the displacement error rather than optimize the CSIs of the PMMs, a task in which it succeeded. However, these displacement error reductions did not necessarily translate into greater overlap between the QPF and QPE footprints at the six precipitation thresholds examined. This explains the lack of significant CSI improvement. When the ML-adjusted QPF footprint has less overlap with the QPE footprint at a given threshold, the contingency table becomes less favorable through a combination of fewer hits, more misses, and more false alarms, which can reduce CSIs despite an improved centroid displacement error.

When constructing a PMM forecast for a given case, shifting the QPFs of every HREF member to the ML centroid discards some of the more accurate spatial information from the top-ranked HREF members for that specific case. To address the lack of spatial spread for the QPFs that are used to generate the ML PMMs, a method was tested that used the weighted average centroid in a different manner. Instead of shifting the centroid of each HREF member to the ML-predicted one, the difference between the weighted average centroid and the ML-predicted centroid was calculated, and all HREF member QPFs were adjusted by this distance. This approach allowed the HREF members to maintain their relative distance away from the weighted average centroid. The result of this change was a PMM that had identical features and an identical shape as the HREF PMM, but shifted toward the ML predicted centroid. Once again, however, the PMMs created from QPFs adjusted using this approach had average CSIs lower than both HREF PMMs and the previous ML PMMs, likely for the same reasons regarding thresholds discussed above. Further study of the best way to create PMMs from the ML-adjusted HREF members should be the subject of future work.

# 4. Summary and Conclusions

ML algorithms were trained to correct the displacement error of the precipitation centroid in the HREF ensemble using data from 350 MCSs that occurred during the warm seasons of 2018-2023. The final Random Forest algorithm was found to produce a displacement error that was ~7% less than the ensemble mean centroid and 12% better than the most accurate HREF member. Reliability diagrams created using all 25 cases that occurred during the FFaIR period showed that ML PoEs had lower $MAD_{Rel}$ values and therefore were closer to the 1:1 line at all but the 3-inch and 5-inch thresholds. Average CSIs for the ML PMMs were slightly lower than the average CSI scores of the HREF PMMs at all but the 1-inch and 2-inch thresholds, but only the difference at the 0.5-inch threshold was statistically significant. Relative to the HREF PMM, CSIs calculated using the neighborhood maximum method showed slightly higher mean values for the ML PMMs at the 2-inch and 3-inch thresholds. Further, object-based analysis showed some improvement in PMM area and eccentricity for the ML PMMs. At every threshold, IoUs for the ML PMMs and ML-adjusted members indicated less overlap with observations than the HREF PMMs and unadjusted members.

Our finding that improved displacement errors do not translate to significantly improved CSIs appears to align with prior research (Done et al. 2004; Ebert et al. 2013; Newman et al. 2019). It is possible that the nature of the PMM construction may dampen the benefits of object-based improvements compared to the PoEs. Since the PoE relies on the direct spatial overlap of raw members to calculate probabilities, reduced displacement errors may impact these forecasts the most (through higher reliability). In contrast, the PMM is a deterministic approximation derived via distribution matching. This process may smooth out the fine-scale spatial improvements made by the ML, preventing the improvements from being fully realized in point-to-point metrics like CSI. Additionally, reducing the displacement error of the MODE precipitation object centroids did not necessarily increase the overlap between the forecast and observed precipitation footprints, limiting potential improvements in CSIs. The MODE centroid is a center-of-mass estimate for the full precipitation object, whereas CSI is evaluated using threshold-specific QPF and QPE footprints. Examination of the QPF footprints at six precipitation thresholds showed that the full-object MODE centroid was often displaced from the threshold-specific forecast footprint being evaluated. This mismatch became more apparent as the threshold increased, when the QPF footprint became smaller, more discontinuous, and less representative of the full object used to calculate the centroid. As a result, a centroid shift that reduced the full-object displacement error did not always correspond to the shift that would maximize QPF–QPE overlap at individual precipitation thresholds. These results suggest that reliably improving CSIs may require approaches beyond a single center-of-mass centroid adjustment optimized only to minimize MODE displacement error.

If aiming to improve CSIs, future work should start with an ML setup which allows the ML to predict centroids which maximize the CSIs of the adjusted QPFs or an object-based metric like IoU. Exploration of whether a PMM created from multiple ML-adjusted and unadjusted QPFs would provide better skill by increasing the spatial diversity from that present in the QPFs used to create the ML PMMs may also assist with this process. The coarseness of the SPC mesoanalysis dataset (40 km grid spacing), may have also limited the amount of useful information the ML could gather from the environmental parameters. As such, any future development of a similar ML-based forecast system may benefit from environmental features sourced from a dataset with a finer resolution. ML may also benefit from information pertaining to the larger-scale environment rather than being limited to the 21 extreme rainfall-related parameters used in the present study. It is also possible that displacement errors may also be related to MCS morphology (as explored in Grams et al. 2006). The HREF ensemble and other CAMs may have larger displacement errors for different MCS types. Prior work has also found that CAMs may have errors in their forecasts of MCS convective mode (e.g., Snively and Gallus 2014, Carlberg et al. 2018, Thielen and Gallus 2019). The output from an algorithm developed to accurately predict MCS morphology (e.g. Cui et al. 2021) may serve as useful input for an ML algorithm aiming to improve MCS displacement errors. In a future study, we will also analyze the results of an ML post-processor that combines the centroid prediction algorithm with an ML algorithm trained to improve intensity errors.

## *Acknowledgments*

This work was funded by NOAA grant #NA230AR4590377. Special thanks to Kyle Hugeback, Josh Schwarz, and Kent Knopfmeier for their assistance with gathering and processing data. The authors also thank Sarah Trojniak and Jimmy Correia for their assistance with code, formatting, and feedback. Additionally, the authors thank the entire FFaIR team for organizing and running the FFaIR experiment.

## *Data Availability Statement.*

MODE output data for the cases occurring from 2018-2024 are available in a publicly accessible repository that does not issue DOIs (https://meteor.geol.iastate.edu/~tyreek/Parsed_MODE_Output/, accessed on 9 Dec 2025). QPF, PMM, and PoE images are available in a publicly accessible repository that does not issue DOIs (https://meteor.geol.iastate.edu/~tyreek/FFAIR/, accessed 9 Dec 2025). The SPC mesoanalysis data (Bothwell et al. 2002) are available upon request. ML code and datasets used for ML training will be made available upon request.